\documentclass[aps,pra,twocolumn,superscriptaddress,showpacs,showkeys,amsmath,amssymb]{revtex4}

\usepackage{amsfonts}
\usepackage{amssymb,amsmath}
\usepackage{mathrsfs}
\usepackage{latexsym}
\usepackage{amsmath}
\usepackage[cp1251]{inputenc}
\usepackage{graphicx}
\usepackage{dcolumn}
\usepackage{bm}
\usepackage{color}

\RequirePackage{ifthen}
\RequirePackage[pdfstartview=FitH]{hyperref}
\begin{document}
	
	\title{Ground-state phases of dilute low-dimensional Bose-Fermi mixtures\\ with three-body interaction}

    \author{V.~Pastukhov\footnote{e-mail: volodyapastukhov@gmail.com}}
	\affiliation{Professor Ivan Vakarchuk Department for Theoretical Physics, Ivan Franko National University of Lviv, 12 Drahomanov Street, Lviv, Ukraine}

	\date{\today}

	
	
	\begin{abstract}
	The equilibrium properties of mixtures composed of non-interacting bosons and spin-polarized fermions with only contact two-boson-fermion (three-body) interaction in lower dimensions are discussed. Mainly focusing on the one-dimensional case and the dilute limit, we predict the existence of a (meta)stable superfluid phase of the system with a non-zero normal density. The trimer phase with the coexistence of composite fermions (two-boson--fermion bound states) and non-trimerized fermions is also identified.
	\end{abstract}
	
	\maketitle
\section{Introduction}
In contrast to many-fermion systems, where the Pauli principle confronts the ground-state collapse, a macroscopic number of bosons requires either repulsive interparticle interaction or finite temperatures to remain stable. This is the reason a matter on a fundamental level is uniquely fermionic. Mixtures of bosons and fermions are the simplest systems in which the two quantum statistics meet. They have attracted attention since the early studies of liquid $^3$He--$^4$He solutions \cite{Bardeen1967,Krotscheck1993}. In ultracold atomic gases, Bose-Fermi mixtures were first realized experimentally via sympathetic cooling \cite{Truscott2001,Schreck2001}. The discovery of heteronuclear Feshbach resonances \cite{Stan2004,Inouye2004} allows tuning of the interspecies interaction and the preparation of degenerate mixtures of chemically different \cite{Park2012} and isotopic \cite{Wu2011} species with arbitrary coupling strength. This discovery allowed to observe the phase-separation interface \cite{Lous2018}, the fermion-mediated interactions between bosons \cite{DeSalvo2019}, the sound propagation from weak to strong interactions \cite{Patel2023}, the mixtures of Bose and Fermi superfluids \cite{FerrierBarbut2014,Roy2017}, as well as the Fermi polarons \cite{Fritsche2021} and the crossover from a polaronic condensate to a Fermi gas of heteronuclear molecules \cite{Duda2023}.

The zero-temperature phase diagram, the role of beyond-mean-field corrections in the thermodynamic properties, and the collective excitations of dilute Bose-Fermi mixtures with a two-body boson-fermion interaction have been well investigated \cite{Saam1969,Molmer1998,Viverit2000,Albus2002,Sogo2002,Viverit2002,Capuzzi2003}. These studies predict that, due to fermion-mediated interactions between bosons \cite{Zheng2021,Manabe2021}, the mixture collapses. At strong boson-fermion repulsion, the Bose-Fermi mixture undergoes phase separation. The stabilization of a mixed state, especially when the bosons are in the majority, requires a finite inter-boson repulsion \cite{Yu2011}. 
In the vicinity of a heteronuclear Feshbach resonance, boson-fermion pairing becomes important, and the mixture is conveniently described by a two-channel model with composite fermions (boson-fermion molecules) included explicitly (the broad and narrow resonances were considered in Refs.~\cite{Avdeenkov2006,Watanabe2008,Song2011,Kharga2017}). For this model, the mean-field phase diagram \cite{Marchetti2008}, the Luttinger theorems for the imbalanced composition \cite{Powell2005}, and the quantum phase transitions that follow from Gaussian fluctuations \cite{Ludwig2011} have been obtained. Beyond the mean field, the $t$-matrix approximation, which is accurate for the paired mixture at low densities of bosons \cite{Massignan2014}, was benchmarked against Monte Carlo simulations \cite{Guidini2015,Bertaina2013}, and applied to investigation of the interaction-induced breakdown of the Bose-Einstein condensation \cite{Fratini2010,Fratini2012}, to analysis of the single-particle \cite{Fratini2013,Manabe2019} and composite fermions \cite{Sogo2013} quasiparticle properties. In systems with boson-fermion number ratios less than one, the mixed state remains stable \cite{Guidini2014,Hryhorchak2023} even without inter-boson repulsion. The stabilization mechanism is provided by the Pauli principle, which guarantees the effective repulsion between molecular and atomic fermions. The mixed-state region can be extended \cite{Pastukhov2024} even at higher boson densities when trimer states are included. Recent studies are mostly focused on the effects of strong boson-fermion interaction \cite{Shen2024,Gualerzi2025}, emergence of medium-induced clusters \cite{GuoTajima2024}, properties of two-dimensional mixtures \cite{Milczewski2022,Pisani2025}, and the quantum droplet formation \cite{Foster2026}. In three dimensions, the strong-coupling setup is complicated by the three-body (fermion--two-boson) sector, where the Efimov effect \cite{Efimov1970,Naidon2017} affects the atom--dimer scattering \cite{Cui2014}, crucially impacting the Bose-Fermi mixture phase diagram.

One-dimensional Bose--Fermi mixtures with weak two-body interactions typically demonstrate Luttinger-liquid behavior. The bosonization analysis of such systems provides insight into instability towards collapse, demixing, or pairing \cite{Cazalilla2003}, and the important exactly solvable case of equal masses and equal couplings \cite{Imambekov2006} serves as a benchmark. In optical lattices, they can be viewed as Luttinger liquids of polarons \cite{Mathey2004}. A different regime is realized when the two-body interactions are tuned to zero, and the leading effective interaction in lower dimensions is the three-body one. Three-body forces arise in cold-atom systems from the virtual excitations of higher-energy states and from the three-body loss \cite{Buchler2007,Daley2009}, from the transverse confinement \cite{Mazets2008}, in driven and Rabi-coupled mixtures \cite{Hammond2022,Tiengo2025} The effective three-body interaction can be engineered both in free space and on a lattice \cite{Petrov2014a,Petrov2014b} (for reviews see Refs.~\cite{Hammer2013,Endo2025,Mistakidis2023}). In one dimension, the three-body interaction is the leading one near a two-body zero crossing \cite{Valiente2019,Pricoupenko2019,Pricoupenko2021,PricoupenkoPetrov2018}. The three-boson problem with contact two- and three-body forces was solved in Refs.~\cite{Nishida2018,Guijarro2018,Pricoupenko2018}, the corresponding pseudo-potential was constructed in Ref.~\cite{Pricoupenko_19}, and the quantum droplets and liquids that result from the competition between two- and three-body forces were studied in Refs.~\cite{Sekino2018,Morera2022,Perez2025}. The zero-temperature thermodynamics and the collective-mode frequencies of the one-dimensional Bose gas with three-body repulsion were obtained in Refs.~\cite{Pastukhov2019,Valiente_Pastukhov2019}. The field-theoretical aspects of the Bose--Fermi dualities for contact interactions were discussed in Refs.~\cite{Sekino2021,Valiente2020,Valiente2021}. The one-dimensional three-body problem with contact triple interaction is kinematically equivalent to a two-body one in two dimensions and exhibits a quantum anomaly \cite{Drut_18,Daza_19}, which was explored in few-body \cite{McKenney2019} and thermodynamic-limit \cite{McKenney2020} contexts. Further studies on the impact of anomaly led to the prediction of Cooper triples \cite{Akagami2021,Tajima2022}, the non-trivial equation of state and sound-speed peak in the three-body crossover \cite{Tajima2024,Tajima2025}, and revealed the competition between pairing and tripling in spinless fermions \cite{Guo2023}. The three-body contact interaction in fractional dimensions is a natural framework for the Efimov-like physics in the four- and five-body sectors \cite{Hryhorchak_22,Polkanov2024,Polkanov2026a,Polkanov2026b}, while exactly in two dimensions providing the semisuper Efimov effect \cite{Nishida2017}.

Despite this progress, the Bose--Fermi mixtures with only the contact two-boson--fermion (three-body) interaction, i.e., the minimal three-body Bose--Fermi system, have not been studied. In the present paper, we consider the ground-state properties of such a one-dimensional setup in the dilute limit, neglecting any two-body interactions between bosons and spin-polarized fermions.

\section{Formulation}
\subsection{Model}
We consider a system of one-dimensional $N_b$ bosons and $N_f$ fermions in volume $L$ with periodic boundary conditions imposed. From both methodological and technical points of view, however, it is more convenient to discuss the properties of the system in a fractional dimension $d$ ($1\le d< 2$), while performing all the explicit calculations in 1D. (A similar use of a fractional dimension for contact three-body interactions can be found in Refs.~\cite{Hryhorchak_22,Polkanov2024}.) The interbosonic and boson-fermionic potentials are assumed to be fine-tuned to the two-body resonances, and the only leading-order effective interaction that survives is the three-body one \cite{Valiente2019,Pricoupenko2019}. The higher-order effective interactions that compete with the three-body one near a two-body zero crossing were analyzed in Ref.~\cite{Pricoupenko2021}. To simplify further discussion we additionally assume that the three-boson interaction, although can be taken into account in spirit of Ref.~\cite{Pastukhov2019}, is much weaker than its boson-boson-fermion counterpart. These assumptions leave us with the following imaginary-time action of the Bose-Fermi mixture
\begin{eqnarray}\label{S}
S=\int_x\,b^{\dagger}\left\{\partial_{\tau}-\xi_b\right\}b
+\int_x\,f^{\dagger}\left\{\partial_{\tau}-\xi_f\right\}f\nonumber\\-\frac{g_{3,\Lambda}}{2}\int_x\,f^{\dagger}(b^{\dagger})^2b^2f,
\end{eqnarray}
where $x=(\tau, {\bf r})$ is the $d+1$ `space-time' position vector $\tau \in [0, \beta)$ and ${\bf r}\in L^d$ (with $\beta\to \infty$ at the end of calculations); $\xi_{b,f}=\varepsilon_{b,f}-\mu_{b,f}$ are the shifted on the chemical potentials $\mu_{b,f}$ a single-particle dispersion relations $\varepsilon_{b,f}=-\frac{\nabla^2}{2m_{b,f}}$. The chemical potentials ensure fixed equilibrium densities $n_{b,f}$ of bosons and fermions, which in turn are described by complex $b(x)$ and Grassmann $f(x)$ fields, respectively. The three-body $\delta$-like interaction is too singular even in $d=1$, and therefore, we are forced to introduce a bare coupling $g_{3,\Lambda}$ that explicitly depends on the ultraviolet (UV) cutoff $\Lambda$. It is also understood that the UV cutoff is set up on the fields' spatial dependence such that only the Fourier harmonics with $|{\bf p}|<\Lambda$ are allowed in (\ref{S}). The inverse cutoff $\Lambda^{-1}$, of course, is reminiscent of the range of the microscopic potential and is taken below as the smallest parameter with the dimension of length in the system. The 'observable' coupling constant $g_3$ is cutoff-independent and should be uniquely related to the three-body binding energy $\epsilon_3$. There is an alternative way \cite{Pricoupenko_19} to overcome the difficulties of a contact three-body interaction that refers to the non-Hermitian pseudo-potential. The latter, however, is not well suited \cite{Hryhorchak_22} for treating four- and five-body problems.

\subsection{Three-body problem and the coupling-constant renormalization}
\begin{figure}[h!]
	\centerline{\includegraphics
		[width=0.45
		\textwidth,clip,angle=-0]{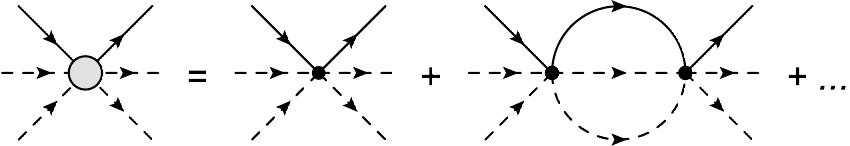}}
	\caption{The series of diagrams contributing to the vacuum three-body vertex function (blob). Dot stands for the bare coupling $g_{3,\Lambda}$. Solid and dashed lines represent fermionic and bosonic propagators, respectively.}\label{t_3_fig}
\end{figure}

Let us consider the minimal composition of the system where the interaction first turns on, namely, two bosons and one fermionic atom. The zero-density limit is realized in our formulation by setting $\mu_{b,f}=0$. Then the exact solution of the three-body problem is obtained by summing up the series of diagrams in Fig.~\ref{t_3_fig} for the three-body vertex function. 
The appropriate calculations were previously performed in Ref.~\cite{Hryhorchak_22} for the equal-mass limit. Being generalized to our case, the computations of Matsubara frequency integrals leave us with the vertex (which coincides with the three-body $t$-matrix)
\begin{eqnarray}\label{t_3}
t^{-1}_3(P)=g^{-1}_{3,\Lambda}+\frac{1}{L^{d}}\sum_{|{\bf s}|<\Lambda}\Pi_b(P+S)|_{i\nu_s\to -\varepsilon_f(s)}
\end{eqnarray}
that depends only on total $d+1$-momentum $P=(\nu_p, {\bf p})$ of three atoms. By $\Pi_b(K)=\frac{\Gamma(1-d/2)}{(4\pi)^{d/2}}m_b^{d/2}\left[\varepsilon_b(k)/2-i\omega_k\right]^{d/2-1}$, we denote the simplest two-boson vacuum scattering bubble. The renormalization can now be performed by absorbing the UV divergences in the definition of the bare coupling $g_{3,\Lambda}$ and simultaneously requiring the $t^{-1}_3(P)$ to have a single node $i\nu_p\to \epsilon_3+i0_{+}$ at the negative real semi-axis. This procedure allows us to relate the observable coupling $g_3>0$ to the two-boson--fermion vacuum bound-state energy 
\begin{eqnarray}
g^{-1}_3=-\frac{\Gamma(1-d)}{(2\pi)^d}\left(\frac{m_b^2m_f}{m_c}\right)^{d/2}|\epsilon_3|^{d-1},
\end{eqnarray}
(here $m_c=2m_b+m_f$ is the composite fermion (trimer) mass). The above relation can be generalized to three non-identical atoms \cite{Polkanov2024}. Finally, we can write down an expression for the three-body vacuum $t$-matrix (\ref{t_3})
\begin{eqnarray}
t^{-1}_3(P)=g^{-1}_{3}\left[1-\frac{\left(p^2/2m_c-i\nu_p\right)^{d-1}}{|\epsilon_3|^{d-1}}\right],
\end{eqnarray}
which possesses a well-defined limit \cite{Pastukhov2019,Valiente_Pastukhov2019} even in 1D. Indeed, for $d\to1$ the prefactor $g^{-1}_3\simeq\frac{1}{2\pi(d-1)}\sqrt{m_b^2m_f/m_c}$ diverges, while the bracket vanishes as $-(d-1)\ln\left[(p^2/2m_c-i\nu_p)/|\epsilon_3|\right]$, so that $t^{-1}_3(P)\to\frac{1}{2\pi}\sqrt{\frac{m_b^2m_f}{m_c}}\ln\frac{|\epsilon_3|}{p^2/2m_c-i\nu_p}$. This logarithmic form is characteristic of a two-dimensional two-body problem, and it is the origin of the logarithmic dependence of the observables below.

The main advantage of the singular (pseudo)-potentials is the possibility of solving the three-body problem exactly even for positive energies, i.e., the scattering states. Particularly, one can easily compute the energy shift $\mathcal{E}_0=\frac{g_3}{2L^{2d}}+o\left(\frac{1}{L^{2d}}\right)$ to the lowest level (${\bf p}={\bf 0}$) in any $1<d<2$. In 1D, however, due to the presence of quantum anomaly \cite{Drut_18,Daza_19}, the appropriate estimation gives zero identically for the ${\bf p}={\bf 0}$ state. It contains a large logarithm in the denominator $\mathcal{E}_{{\bf p}\to{\bf 0}}= \frac{2\pi}{m_bL^{2}}\sqrt{\frac{m_c}{m_f}}\left[\frac{1}{\ln(L/a_3)}+O\left(\frac{1}{\ln^2(L/a_3)}\right)\right]$ (here $a_3$ is the width of the three-body bound state) for the low-lying states.

\section{'Upper branch' behavior}
The considered Bose-Fermi system possesses at least two distinct thermodynamically (meta)stable phases in the dilute limit. The first one is a mixture of fermions that weakly interact with an almost non-depleted BEC of bosons. The second phase is characterized by the presence of trimers, each consisting of exactly two bosonic atoms and one fermionic atom. Depending on the composition (i.e., densities $n_{b,f}$ ratio), such a system may or may not contain a BEC, possessing one or two Fermi surfaces.

Let us first discuss aspects of the 'standard' theory of weakly interacting Bose-Fermi mixtures. Although this phase is metastable (i.e., does not provide the absolute minimum of the thermodynamic potential), it can be observed in the quench dynamics of the system when the three-body interaction is suddenly switched on from zero to some finite (but small) magnitude. The calculation scheme of treating bosons in this subsection is adopted from the Hugenholtz-Pines paper \cite{Hugenholtz1959}, generalized \cite{Hryhorchak2023} to a case of Bose-Fermi mixtures. In $d>1$, the BEC is robust to the presence of interaction (even effective, induced by the fermionic environment) between bosons, so the lowest (scattering) level is macroscopically occupied, and we can separate \cite{Bogoliubov1947} the condensate mode $b(x)=b_0+\tilde{b}(x)$ (with a constraint $\int_{{\bf r}}\tilde{b}=0$). In the strictly 1D case, any non-zero inter-bosonic repulsion totally destroys the Bose condensate. However, it is well-known that the Bogoliubov theory reproduces the first two terms of the exact energy for the exactly solvable Lieb-Liniger model \cite{Lieb1963} in the dilute limit. Therefore, we can expect that our consideration is capable of capturing the thermodynamics of the weakly interacting Bose-Fermi mixture even when $d=1$. The transformed action (\ref{S})
\begin{eqnarray}\label{S_b0}
&& S=\beta L^d\mu_b|b_0|^2+\int_x\,\tilde{b}^{\dagger}\left\{\partial_{\tau}-\xi_b\right\}\tilde{b}\nonumber\\
&&+\int_x\,f^{\dagger}\left\{\partial_{\tau}-\xi_f\right\}f-\frac{g_{3,\Lambda}}{2}\int_x\,f^{\dagger}f\left\{|b_0|^2\right.\nonumber\\
&&\left.+b_0^*\tilde{b}+\tilde{b}^{\dagger}b_0+\tilde{b}^{\dagger}\tilde{b}\right\}^2,
\end{eqnarray}
now contains additional interaction vertices associated with the falling down (jumping out) of bosons from (into) the Bose condensate.
\subsection{Mean-field analysis}
\begin{figure}[h!]
	\centerline{\includegraphics
		[width=0.25
		\textwidth,clip,angle=-0]{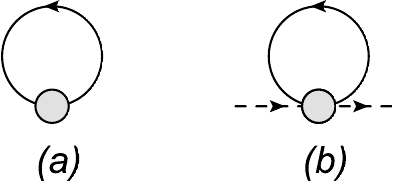}}
	\caption{The MF contribution to the grand potential $(a)$; bosonic self-energy correction $(b)$. Note that condensate lines are not shown, and in both cases blob denotes the series presented in Fig.~\ref{t_3_fig}, but with the modified propagators at finite densities.}\label{Omega_MF_fig}
\end{figure}

It is well-known that for the extremely dilute systems $a_3^dn_{b,f}\to 0$, the Bose-condensate depletion can be neglected, and the mean-field (MF) contribution to the thermodynamic potential is the most important. In the 1D case, when the number of fermions is small, the impact of the quantum fluctuations \cite{Jager2020} is negligible in comparison to the MF results \cite{Volosniev2017,Pastukhov2019_imp,Panochko2019}. Calculating the grand potential in the mean-field approximation requires the summation of diagrams with a minimal number of Bose-condensate lines. It is easy to figure out that the appropriate contribution comes from a diagram in Fig.~\ref{Omega_MF_fig}~$(a)$, 
where the blob (see Fig.~\ref{t_3_fig}) now encounters the finiteness of the chemical potential of fermions and should contain (especially in 1D) the simplest self-energy insertion $\Sigma_b(P)$ Fig.~\ref{Omega_MF_fig}~$(b)$ to the bosonic propagator. In fact, this means that the three-body vertex  $\mathcal{T}_3(P)$ at finite densities should be determined by the system of two coupled non-linear integral equations. Still, for dilute mixtures, the situation is manageable. First, one can omit the dependence on $d+1$-momentum in the bosonic self-energy and keep only $\Sigma_b(0)\neq 0$. Secondly, the remaining equation for $\mathcal{T}_3(P)$ can be systematically solved by iteration. After this, we are in a position to write down the thermodynamic potential density
\begin{align}\label{Omega_MF}
 \frac{\Omega_{MF}}{L^d}=\frac{\Omega^{(0)}_f}{L^d}-\mu_b|b_0|^2+\frac{|b_0|^4}{2L^d}\sum_{|{\bf p}|\le p_f}\mathcal{T}_3(P)|_{i\nu_p\to \xi_f(p)},
\end{align}
where $p_f=\sqrt{2m_f\mu_f}$, and $\Omega^{(0)}_f=\sum_{|{\bf p}|\le p_f}\xi_f(p)$ stands for the ideal Fermi gas contribution. Note that the bare coupling $g_{3,\Lambda}$ fell out of the final result (\ref{Omega_MF}) for the MF thermodynamic potential, and all observables fully depend on $g_3$. In 1D, the finite-density three-body vertex $\mathcal{T}_3(P)$ can be represented via elementary functions \cite{Hryhorchak_24}.

With $\Omega_{MF}$ in hand, we can relate the chemical potentials of bosons and fermions
\begin{eqnarray}\label{}
-\frac{\partial}{\partial \mu_{b,f}}\frac{\Omega_{MF}}{L^d}=n_{b,f},
\end{eqnarray}
to the equilibrium densities $n_b$ and $n_f$. Minimizing $\Omega_{MF}$ with respect to the Bose condensate density $|b_0|^2$, one calculates $\mu_b$. To obtain $\mathcal{T}_3(P)$, we also have to compute the bosonic self-energy
\begin{eqnarray}\label{}
\Sigma_b(0)-\mu_b=\frac{\partial^2}{\partial b^*_0\partial b_0}\frac{\Omega_{MF}}{L^d}.
\end{eqnarray}
Together with formula \ref{Omega_MF}, this system of coupled equations has to be solved self-consistently. In the dilute limit $a_3^dn_{b,f}\ll 1$, however, there is no need for such precision, because the two-body insertions in the three-body vertex as well as the Bogoliubov-like contributions provide the next-to-leading-order corrections.

The explicit calculations in $d>1$ leave us with the result
\begin{eqnarray}\label{MF_d}
n_b=|b_0|^2,\ \ \mu_b=n_fn_bg_{3},\ \
\mu_f=\mu^{(0)}_f+\frac{1}{2}n_b^2g_3,
\end{eqnarray}
where $\mu^{(0)}_f=2\pi[\Gamma(1+d/2)n_f]^{2/d}/m_f$ is the Fermi energy of ideal Fermi gas. The thermodynamic stability of the mixed state implies $\frac{\partial \mu_f}{\partial n_f}>0$, $\frac{\partial \mu_b}{\partial n_b}>0$ and $\frac{\partial \mu_f}{\partial n_f}\frac{\partial \mu_b}{\partial n_b}-\frac{\partial \mu_f}{\partial n_b}\frac{\partial \mu_b}{\partial n_f}>0$. Within our discussion, the first two inequalities are always satisfied, while the last one requires
\begin{eqnarray}\label{stab_cond}
\mu^{(0)}_f>\frac{d}{2}n_b^2g_3,
\end{eqnarray}
i.e., the density of fermions should not be too small for the stabilization of the mixture. Up to leading order in the diluteness parameter, our MF consideration yields in 1D very similar formulas to those given by Eqs.~(\ref{MF_d}), but with $g_3$ replaced by the effective three-body coupling $g_{3,\textrm{eff}}$. In order to obtain some reasonable results in 1D, we need to incorporate the simplest self-energy insertion $\Sigma_b(0)=2|b_0|^2n_fg_{3,\textrm{eff}}$ in the bosonic propagator. This is very similar to the problem of a 2D Bose gas, which is not a coincidence, since the three-body problem in 1D is kinematically identical to the two-body one in 2D.
The effective coupling constant introduced, $g_{3,\textrm{eff}}$, depends on the density ratio. Particularly, when the density of bosons is of the same order as or less than the density of fermions
\begin{eqnarray}\label{g_3com}
g^{-1}_{3,\textrm{eff}}=\frac{m_b}{\pi}\sqrt{\frac{m_f}{m_c}}|\ln(a_3n_f)|+O(1),
\end{eqnarray}
and in the inverse limit, we find 
\begin{eqnarray}\label{}
g^{-1}_{3,\textrm{eff}}=\frac{m_b}{2\pi}\sqrt{\frac{m_f}{m_c}}\left[|\ln(a^2_3n_bn_f)|\right.\nonumber\\
\left.+\ln|\ln(a^2_3n_bn_f)|\right]+O(1).
\end{eqnarray}
Recall that the above results are valid in the limit $a_3n_{b,f}\ll 1$. In both cases, $g_{3,\textrm{eff}}$ is calculated with logarithmic accuracy, and more precise calculations [i.e., terms $\mathcal{O}(1)$] require an account of the beyond-MF corrections. The limits of applicability of the adopted approximation also require the second term in $\mu_f$ to be much smaller than the first one. In other words, the concentration of fermions should not be too small: $n_f/n_b\gg 1/\sqrt{|\ln(a^2_3n_bn_f)|+\ln|\ln(a^2_3n_bn_f)|}$. The latter conclusion is consistent with the stability condition (\ref{stab_cond}) for the existence of a mixed state rewritten in 1D
\begin{eqnarray}\label{MF_stab}
\frac{n_f}{n_b}>\frac{\sqrt{m_fg_{3,\textrm{eff}}}}{\pi}.
\end{eqnarray}
Thus, the Bose-Fermi mixture with three-body interaction is always stable for the commensurate densities of bosons and fermions. The system remains stable even when the number of fermions greatly exceeds the number of bosonic atoms, $n_f\gg n_b$. The inverse limit breaks down the thermodynamicity of the mixture. The existence of a stable phase is quite surprising, because the original model (\ref{S}) includes no inter-bosonic repulsion, and one might naively expect the system to be unstable towards collapse. 
\subsection{Beyond-mean-field effects}
\begin{figure}[h!]
	\centerline{\includegraphics
		[width=0.45
		\textwidth,clip,angle=-0]{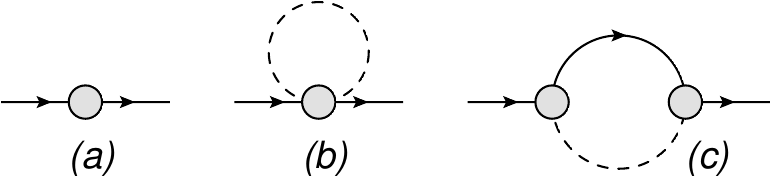}}
	\caption{The first few terms of the fermionic self-energy: the MF $(a)$, and beyond-MF $(b)$, $(c)$. Note that the dashed lines denote here all (normal and anomalous) bosonic Green's functions.}\label{Fermi_self-en_fig}
\end{figure}

It is well-known that the effect of quantum fluctuations is important in lower dimensions; therefore, one has to evaluate the impact of the simplest beyond-mean-field corrections to the system's thermodynamics. The best way to do this is to calculate the propagator of the fermionic subsystem. The MF contribution is presented in Fig.~\ref{Fermi_self-en_fig},
together with the first beyond-mean-field corrections. Note that single diagrams $(b)$ and $(c)$ denote the sum of three and four diagrams, respectively, with the insertions of all possible normal and anomalous bosonic propagators. The anomalous self-energy part (with two incoming bosonic lines) can be approximated by 
\begin{eqnarray}\label{}
\hat{\Sigma}_b(0)=\frac{\partial^2}{(\partial b^*_0)^2}\frac{\Omega_{MF}}{L^d}=\left\{\begin{array}{c}
b^2_0n_fg_3, \ \ d>1\\
b^2_0n_fg_{3,\textrm{eff}}, \ \ d=1
\end{array}\right..
\end{eqnarray}
An explicit result of the fermionic self-energy calculations can be found in the Appendix. At this stage, it is mandatory to take into account the Bose condensate depletion. Of course, there is no BEC exactly when $d=1$ and the one-body density matrix of bosons indicates the quasi-long-range order, but being rewritten through the total density of bosons $n_b$, the final expression for $\Sigma_f(P)$ is well-defined even in 1D. The chemical potential of the Fermi component can be obtained by imposing the condition $\mu_f=\mu^{(0)}_f+\Sigma^R_f(0,p_f)$ on the retarded self-energy $\Sigma^R_f(\nu,p)=\Sigma_f(P)_{i\nu_p\to \nu+i0_+}$. The meaning of this identity is clear: interaction leaves the radius of the Fermi surface unchanged. We have explicitly calculated the diagrams for the physically most relevant case $d=1$ in the limit of weak interaction and commensurate densities of both components $\mu_b\ll\mu^{(0)}_f$. These calculations revealed that the sum of diagrams of type $(c)$ presented in Fig.~\ref{Fermi_self-en_fig} is of a subleading order $\propto g^2_3$ in $d>1$. Exactly in 1D, the prefactor of the $g^2_3$-term equals zero identically. Therefore, up to two loops we have
\begin{eqnarray}\label{mu_f}
\mu_f=\mu^{(0)}_f+\frac{1}{2}n_b^2g_{3,\textrm{eff}}\left[1-\frac{2}{\pi}\sqrt{m_bn_fg_{3,\textrm{eff}}/n_b}\right].
\end{eqnarray}
Corrections to the chemical potential of the Bose gas can be obtained using an obvious relation $\frac{\partial \mu_b}{\partial n_f}=\frac{\partial \mu_f}{\partial n_b}$. Therefore, differentiating Eq.~(\ref{mu_f}) with respect to $n_b$ and then integrating the result over $n_f$ one obtains
\begin{eqnarray}\label{mu_b}
\mu_b=n_bn_fg_{3,\textrm{eff}}\left[1-\frac{1}{\pi}\sqrt{m_bn_fg_{3,\textrm{eff}}/n_b}\right],
\end{eqnarray}
where the 'initial' condition $\mu_b|_{n_f=0}=0$ is imposed. Equation (\ref{mu_b}) formally reproduces the first two terms in the series expansion for the chemical potential of a 1D Bose gas with the two-body coupling $n_fg_{3,\textrm{eff}}$ (Lieb-Liniger model). In the adopted approximation, a similar behavior of thermodynamic functions is intrinsic \cite{Pastukhov2019} for the Bose gas with three-body interaction. Note that an analogy between the considered system and the Lieb-Liniger model is only established up to the first beyond-mean-field corrections. The higher-order terms in thermodynamic functions differ for the two systems.

A somewhat paradoxical peculiarity of the Bose-Fermi mixtures with only three-body interaction is the system's superfluidity: the presence of fermions, on the one hand, causes the Bose gas to display superfluid behavior, while on the other hand, the superfluid density is constantly depleted even at absolute zero. To study this depletion effect, we assume that all bosons are moving (as a whole) with small velocity ${\bf v}$. The modified action is readily obtained from $S$ by means of local gauge transformation of field operators $b(x)\to e^{im_b{\bf v}{\bf r}}b(x)$, $b^{\dagger}(x)\to e^{-im_b{\bf v}{\bf r}}b^{\dagger}(x)$. The transformation shifts the chemical potential $\mu_b\to\mu_b-m_bv^2/2$ and single-particle dispersion $\varepsilon_b(q)\to\varepsilon_b(q)+{\bf v}{\bf q}$ of bosons. Then, the thermodynamic potential of the system up to first non-vanishing terms at small velocities ${\bf v}$s reads
\begin{eqnarray}\label{Omega_v}
\Omega_{\bf v}=\Omega_{{\bf v}={\bf 0}}+N_b\frac{m_bv^2}{2}+\frac{1}{2\beta}\langle\left(\int_xb^{\dagger}{\bf v}\nabla b\right)^2\rangle,
\end{eqnarray}
where $\langle \dots\rangle$ denotes (thermal) averaging with action (\ref{S}) (i.e. action of motionless system). From Eq.~(\ref{Omega_v}), the superfluid density $n_s$ can be extracted as follows: $\left(\Omega_{\bf v}-\Omega_{{\bf v}={\bf 0}}\right)/L^d=n_s\frac{m_bv^2}{2}$. Within the MF approximation, the latter quantity coincides with the total density of Bose atoms, and the depletion of $n_s$ first appears at the beyond-mean-field level. In what follows, we are interested in the simplest beyond-mean-field terms
\begin{figure}[h!]
	\centerline{\includegraphics
		[width=0.20
		\textwidth,clip,angle=-0]{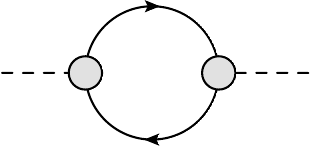}}
	\caption{The first beyond-mean-field corrections to normal (for one incoming and one outgoing external lines) and anomalous (two incoming bosonic lines).}\label{Bose_self-en_fig}
\end{figure}
contributing to normal and anomalous bosonic Green's functions. From the structure of the action (\ref{S_b0}), it is easy to find out that both self-energy parts are given (see Fig.~\ref{Bose_self-en_fig})
\begin{eqnarray}\label{Delta_Sigma}
\Delta\Sigma_b(Q)=\Delta\hat{\Sigma}_b(Q)=g^2_3|b_0|^6\Pi_f(Q),
\end{eqnarray}
up to constant prefactor, by the particle-hole fermionic bubble $\Pi_f(Q)=\frac{1}{L^d}\sum_{|{\bf p}|\le p_f}\left[\frac {1}{\xi_f(p)-\xi_f(|{\bf p}+{\bf q}|)-i\omega_q}+\textrm{c.c.}\right]$. In the adopted approximation, one is free to replace $|b_0|^6\to n_b^3$, and again in 1D the coupling $g_3$ should be treated as $g_{3,\textrm{eff}}$. Further details of somewhat tedious, although straightforward, calculations of the superfluid density can be found in Appendix~B. The final result is
\begin{eqnarray}\label{n_s}
\frac{n_s}{n_b}=1+\frac{4}{d}\frac{(g_3n_b)^2}{\beta L^d}\sum_Q\frac{\varepsilon_b(q)\Pi_f(Q)}{\left[\omega^2_q+E^2(q)\right]^3}\nonumber\\
\times[i\omega_q+\varepsilon_b(q)]\left\{[i\omega_q+\varepsilon_b(q)]^2+2\mu_b\varepsilon_b(q)\right\},
\end{eqnarray}
where $E(q)=\sqrt{\varepsilon^2_b(q)+2\mu_b\varepsilon_b(q)}$ is the Bogoliubov spectrum of the Bose subsystem, and we have already taken into account the MF identities for the self-energies $\Sigma_b(0)=2\mu_b$ and $\hat{\Sigma}_b(0)=\mu_b$. In general, the result (\ref{n_s}) is a complicated function of densities of constituents and their atomic mass ratios that should be obtained only through numerical integration. In 1D, however, for commensurate mixtures, i.e. when $n_b\sim n_f$ (or $\mu_b\ll\mu_f$), the calculations can be performed analytically (see Appendix~B for details)
\begin{eqnarray}\label{n_s_1D}
\frac{n_s}{n_b}=1-\left(\frac{m_fn_bg_{3,\textrm{eff}}}{\pi^2n_f}\right)^2,
\end{eqnarray}
with the effective coupling $g_{3,\textrm{eff}}$ given by Eq.~(\ref{g_3com}).

\section{Trimer phase}
An important feature of the model under consideration is the existence of a single three-body bound state composed of two bosons and one fermion. The latter fact suggests a possible emergence of the phase with a macroscopic number of trimers, at least in the extremely dilute system. This is a situation somewhat similar to the dimer phase \cite{Guidini2014,Hryhorchak2023,Pastukhov2024} of Bose-Fermi mixtures with two-body interactions in higher dimensions. A naive comparison of both mixtures leads to a possible stability region of the non-interacting bosons coupled to the spin-polarized fermions by three-body forces: the mechanically stable state is realized when all bosons are involved in the trimers, i.e., $n_f>n_b/2$. In order to reveal properties of the trimer-fermion mixture, let us rewrite the initial action (\ref{S}) explicitly introducing complex Grassmann fields, $c(x)$, describing composite fermions
\begin{eqnarray}\label{S_c}
S=\int_x\,b^{\dagger}\left\{\partial_{\tau}-\xi_b\right\}b
+\int_x\,f^{\dagger}\left\{\partial_{\tau}-\xi_f\right\}f\nonumber\\+g^{-1}_{3,\Lambda}\int_x\,c^{\dagger}c-\frac{1}{\sqrt{2}}\int_x\,\left\{c^{\dagger}fb^2+\textrm{h.c.}\right\}.
\end{eqnarray}
Working in the dilute limit $a_3n_{b,f}\ll 1$, where the bosonic chemical potential is approximately half of the three-body binding energy (while $\mu_f>0$ to provide the non-zero density of free fermions), one obtains the grand potential of the system
\begin{eqnarray}\label{Omega_c}
\Omega_{MF}=\Omega^{(0)}_f+\frac{1}{\beta}\sum_{P}\ln\mathcal{T}_3(P),
\end{eqnarray}
where $\mathcal{T}_3(P)$ is the dressed trimer propagator $\langle c^{\dagger}_Pc_P\rangle$. The latter is approximated by the series of diagrams presented in Fig.~(\ref{t_3_fig}) (with the solid line representing the Green's function of an ideal Fermi gas). This is the simplest way to include the many-body effects, and the only modification required is the replacement of the sum in r.h.s. of Eq.~(\ref{t_3}) by $\frac{1}{L^{d}}\sum_{p_f<|{\bf s}|<\Lambda}\Pi_b(P+S)|_{i\nu_s\to -\xi_f(s)}$. Even though Eq.~(\ref{Omega_c}) is written down as a grand potential of two ideal Fermi gases, it contains the contribution from the trimer-fermion scatterings. The expression for $\Omega_{MF}$ can be obtained by using an identity
\begin{eqnarray}\label{}
\frac{\partial}{\partial g^{-1}_3}\frac{\Omega_{MF}}{L^d}=-\langle c^{\dagger}_Pc_P\rangle
\end{eqnarray}
that relates the $\Omega$-potential to the exact trimer propagator. In what follows, by calculating the Green function of composite particles, we are in a position to obtain (via integration over the three-body coupling constant) all thermodynamic characteristics of the Bose-Fermi mixture. Scaling arguments reveal that in the dilute limit, the relative correction to the trimers' chemical potential $\mu_c=2\mu_b+\mu_f\sim -|\epsilon_3|$ is small, $\Delta\mu_c/|\epsilon_3|\approx g_3n_f\Pi_b(0)\sim n_fa^d_3$ (here $\Pi_b(Q)$ is the bosonic particle-particle bubble). This naive estimate is not entirely correct because one can find an infinite number of diagrams that contribute to the trimer self-energy and are of the same order of magnitude.
\begin{figure}[h!]
	\centerline{\includegraphics
		[width=0.475
		\textwidth,clip,angle=-0]{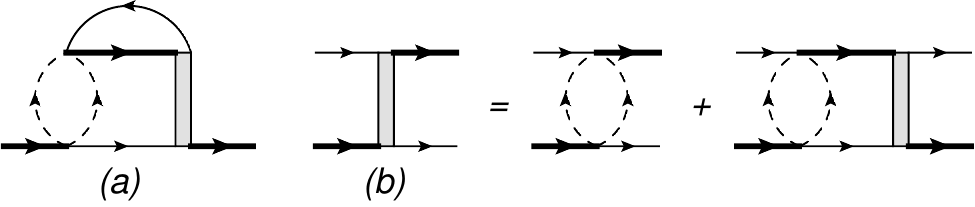}}
	\caption{The trimer self-energy insertion $(a)$. Bold line denotes the vacuum-like trimer propagator. The trimer-fermion vertex (rectangular) denotes the infinite sum of diagrams that are summed up by the integral equation $(b)$.}\label{trimer_self-en_fig}
\end{figure}
Figure~\ref{trimer_self-en_fig} represents this series. In the limit of extreme dilution $n_{f,b}a^d_3\ll 1$, one can neglect the density dependence in the internal lines of the integral equation presented in Fig.~\ref{trimer_self-en_fig}~$(b)$, and set the momenta of the external lines to zero. Then, the trimer self-energy presented by diagram $(a)$ is approximated by
\begin{eqnarray}\label{Sigma_c}
\Sigma_c(P)\approx n_f\left[\Pi_b(0)-\mathcal{T}_{cf}(0)\right],
\end{eqnarray}
with $\mathcal{T}_{cf}(0)$ being the zero-momentum limit of vacuum trimer-fermion $t$-matrix.
The first term in (\ref{Sigma_c}) exactly cancels with the density-dependent one from $\mathcal{T}_3(p)$, and one concludes that the self-energy of the trimer propagator is $-n_f\mathcal{T}_{cf}(0)$. The specific feature of the low-dimensional vacuum scatterings is that the scattering amplitude vanishes $\mathcal{T}_{cf}(0)=0$ at zero energy of colliding particles. In our case, when densities of components are small, although finite, it means that zero momentum should be treated as $p_f$. As a consequence, our initial estimation for the correction to the trimers' chemical potential induced by trimer-fermion interaction $\Delta\mu_c\sim n_fa^d_3|\epsilon_3|$ should be replaced by $\Delta\mu_c\sim n_fa^d_3\mu_f$. The latter result confirms a weak coupling between trimers and fermions in the low-dimensional dilute Bose-Fermi mixtures with the three-body interaction.

\section{Summary and perspectives}
In conclusion, we have found two (at least metastable) phases of dilute Bose-Fermi mixtures with a point-like three-body interaction in lower dimensions. The first one is characterized by the presence of repulsively weakly-interacting bosons immersed in an almost ideal Fermi gas. The induced effective two-body inter-boson repulsion makes the system thermodynamically stable and manifests superfluidity, with the superfluid density partially suppressed by the interaction with fermions. Within the beyond-mean-field consideration, we have analyzed the stability conditions and calculated the superfluid density for mixtures with commensurate densities of Fermi and Bose components.

The second phase lowers the system's total energy by organizing stable trimers composed of two bosons and one fermionic atom. This system can be viewed as a mixture of two almost ideal Fermi gases in the dilute limit. Using qualitative arguments based on the peculiarities of low-dimensional scattering processes, we have demonstrated a weakness of the effective trimer-fermion interaction. Further research is required to quantitatively characterize the trimer-fermion scattering properties, especially in the one-dimensional case, where even a weak interaction can drastically shift the fermionic behavior from the Fermi to the Luttinger liquid paradigm. From an experimental point of view, the required fine-tuning of the two-body interactions suggests that mixtures near a two-body zero crossing \cite{Pricoupenko2019} are the most promising candidates. Among the natural extensions of the present work are the effects of a weak three-boson interaction, which can be taken into account in the spirit of Ref.~\cite{Pastukhov2019}, and of a finite temperature. 

The considered system is interesting from the few-body perspective in any $1\le d<2$. A kinematic parallelism between a $d$-dimensional collection of particles interacting via the three-body contact potential and a $2d$-dimensional system with pairwise point-like interaction predetermines the few-body physics of our model. Particularly, in fractional dimensions, one can expect the emergence of the Efimov-like effect \cite{Hryhorchak_22,Polkanov2024} in four- and five-body sectors. In complete analogy to the higher-dimensional Bose-Fermi mixtures \cite{Pastukhov2024,Pricoupenko2025} with two-body contact interaction tuned to the unitary limit, universal non-Efimovian tetramers should change the phase diagram of our system close to the upper critical dimension $d=2$. Precisely in one spatial dimension, our system at low boson densities should have much in common with two-dimensional setups \cite{Milczewski2022,Pisani2025} with pairwise contact interactions.

\begin{center}
	{\bf Acknowledgements}
\end{center}
Discussions with Dr. O.~Hryhorchak and V.~Polkanov on related problems are gratefully acknowledged. 

\section{Appendices}
\subsection{Fermionic self-energy calculations}
After Matsubara frequency integration, the fermionic self-energy presented in Fig.~\ref{Fermi_self-en_fig} reads
\begin{eqnarray}\label{}
\Sigma_f(P)=\Sigma^{(a)}_f(P)+\Sigma^{(b)}_f(P)+\Sigma^{(c)}_f(P),
\end{eqnarray}
where the MF contribution and two ideologically different beyond-MF terms:
\begin{eqnarray}\label{}
\Sigma^{(a)}_f(P)=\frac{1}{2}|b_0|^4\mathcal{T}_3(P),\\
\Sigma^{(b)}_f(P)=\frac{g_3|b_0|^2}{L^d}\sum_{{\bf k}}\frac{2[\varepsilon_b(k)-E(k)]+\mu_b}{2E(k)},\\
\Sigma^{(c)}_f(P)=-\frac{g^2_3|b_0|^6}{L^d}\sum_{{\bf k}}\frac{\varepsilon_b(k)}{E(k)}\nonumber\\
\times\left\{\frac{\theta(\xi_f(|{\bf k}+{\bf p}|))}{E(k)+\xi_f(|{\bf k}+{\bf p}|)-i\nu_p}\right.\nonumber\\
\left.-\frac{\theta(-\xi_f(|{\bf k}+{\bf p}))|}{E(k)-\xi_f(|{\bf k}+{\bf p}|)+i\nu_p}\right\}.
\end{eqnarray}
Here $\theta(\dots)$ is the Heaviside step function; coupling $g_3$ should be replaced by $g_{3,\textrm{eff}}$ in 1D. The above equations should be rewritten via the density of bosons $n_b$ rather than the Bose condensate density $|b_0|^2$. The appropriate relation between these two quantities is well-known in the Bogoliubov approximation
\begin{eqnarray}\label{}
n_b=|b_0|^2+\frac{1}{L^d}\sum_{{\bf k}}\frac{\varepsilon_b(k)+\mu_b-E(k)}{2E(k)},
\end{eqnarray}
and by equating $|b_0|^2$ with the subsequent substitution into three terms of $\Sigma_f(P)$, we obtain
\begin{eqnarray}\label{}
\Sigma_f(P)=\frac{1}{2}n_b^2\mathcal{T}_3(P)+\Sigma^{(c)}_f(P)|_{|b_0|^2\to n_b}\nonumber\\
-\frac{g_3n_b}{L^d}\sum_{{\bf k}}\frac{E(k)-\varepsilon_b(k)}{2E(k)}.
\end{eqnarray}
Note that the latter equation is infrared finite even in 1D, where the Bose condensate is absent.

\subsection{Superfluid density derivation}
Within the adopted approximation, the average in Eq.~(\ref{Omega_v}) is rewritten in terms of normal and anomalous bosonic Green's functions as follows
\begin{eqnarray}\label{average}
\frac{1}{2\beta}\langle\left(\int_xb^{\dagger}{\bf v}\nabla b\right)^2\rangle=-\frac{v^2}{2d\beta}\sum_{Q}q^2\left[\langle b^{\dagger}_Qb_Q \rangle^2\right.\nonumber\\
\left.-|\langle b_Qb_{-Q} \rangle|^2\right].
\end{eqnarray}
It is straightforward to show that any vertex corrections are of subleading order. The self-energy insertions (\ref{Delta_Sigma}) modify the bosonic correlation functions
\begin{eqnarray}
&&\langle b^{\dagger}_Qb_Q \rangle=\frac{i\omega_q+\varepsilon_b(q)+\mu_b}{\omega^2_q+E^2(q)}\nonumber\\
&&-n^3_bg^2_3\Pi_f(Q)\left[\frac{i\omega_q+\varepsilon_b(q)}{\omega^2_q+E^2(q)}\right]^2,\\
&&\langle b_Qb_{-Q} \rangle=-\frac{\mu_b}{\omega^2_q+E^2(q)}\nonumber\\
&&-n^3_bg^2_3\Pi_f(Q)\frac{\omega^2_q+\varepsilon^2_b(q)}{\left[\omega^2_q+E^2(q)\right]^2}.
\end{eqnarray}
Being substituted into Eq.~(\ref{average}), these correlators produce the result (\ref{n_s}) for the depletion of the superfluid density.

For commensurate densities of Bose and Fermi subsystems, the sum in Eq.~(\ref{n_s}) simplifies [for $\mu_b\ll\mu_f$ we can approximately write $E(q)\approx \varepsilon_b(q)$]
\begin{eqnarray}\label{average_App}
\frac{4}{d}\frac{(g_3n_b)^2}{\beta L^d}\sum_Q\frac{\varepsilon_b(q)\Pi_f(Q)}{[\varepsilon_b(q)-i\omega_q]^3}.
\end{eqnarray}
In 1D, the fermionic polarization bubble is expressed via elementary functions
\begin{eqnarray}
\Pi_f(Q)=-\frac{m_f}{2\pi q}\ln\frac{\omega^2_q+\omega^2_+(q)}{\omega^2_q+\omega^2_-(q)},
\end{eqnarray}
(where $\omega_{\pm}(q)=|p_fq/m_f\pm \varepsilon_f(q)|$ are two branches of collective modes in a 1D ideal Fermi gas) and making use of contour integration, Eq.~(\ref{average_App}) can be partially integrated
\begin{eqnarray}\label{}
-\left(\frac{g_3n_b}{\pi}\right)^2m_f\int_{0}^{\infty}\frac{dq}{q}\left[\frac{\varepsilon_b(q)}{[\varepsilon_b(q)+\omega_-(q)]^2}\right.\nonumber\\
\left.-\frac{\varepsilon_b(q)}{[\varepsilon_b(q)+\omega_+(q)]^2}\right].
\end{eqnarray}
The latter integral is equal to $1/(2\mu_f)=m_f/(\pi n_f)^2$ for any mass ratios $m_b/m_f$ yielding result (\ref{n_s_1D}) from the main text.


\begin{thebibliography}{99}
\bibitem{Bardeen1967} J. Bardeen, G. Baym, and D. Pines, \href{https://doi.org/10.1103/PhysRev.156.207}{Phys. Rev. {\bf 156}, 207 (1967).}

\bibitem{Krotscheck1993} E. Krotscheck and M. Saarela, \href{https://doi.org/10.1016/0370-1573(93)90004-W}{Phys. Rep. {\bf 232}, 1 (1993).}

\bibitem{Truscott2001} A. G. Truscott, K. E. Strecker, W. I. McAlexander, G. B. Partridge, and R. G. Hulet, \href{https://doi.org/10.1126/science.1059318}{Science {\bf 291}, 2570 (2001).}

\bibitem{Schreck2001} F. Schreck, L. Khaykovich, K. L. Corwin, G. Ferrari, T. Bourdel, J. Cubizolles, and C. Salomon, \href{https://doi.org/10.1103/PhysRevLett.87.080403}{Phys. Rev. Lett. {\bf 87}, 080403 (2001).}

\bibitem{Stan2004} C. A. Stan, M. W. Zwierlein, C. H. Schunck, S. M. F. Raupach, and W. Ketterle, \href{https://doi.org/10.1103/PhysRevLett.93.143001}{Phys. Rev. Lett. {\bf 93}, 143001 (2004).}

\bibitem{Inouye2004} S. Inouye, J. Goldwin, M. L. Olsen, C. Ticknor, J. L. Bohn, and D. S. Jin, \href{https://doi.org/10.1103/PhysRevLett.93.183201}{Phys. Rev. Lett. {\bf 93}, 183201 (2004).}
\bibitem{Park2012} J. W. Park, C.-H. Wu, I. Santiago, T. G. Tiecke, S. Will, P. Ahmadi, and M. W. Zwierlein, \href{https://doi.org/10.1103/PhysRevA.85.051602}{Phys. Rev. A {\bf 85}, 051602(R) (2012).}
\bibitem{Wu2011} C.-H. Wu, I. Santiago, J. W. Park, P. Ahmadi, and M. W. Zwierlein, \href{https://doi.org/10.1103/PhysRevA.84.011601}{Phys. Rev. A {\bf 84}, 011601 (2011).}
\bibitem{Lous2018} R. S. Lous, I. Fritsche, M. Jag, F. Lehmann, E. Kirilov, Bo Huang, and R. Grimm, \href{https://doi.org/10.1103/PhysRevLett.120.243403}{Phys. Rev. Lett. {\bf 120}, 243403 (2018).}
\bibitem{DeSalvo2019} B. J. DeSalvo, K. Patel, G. Cai, and C. Chin, \href{https://doi.org/10.1038/s41586-019-1055-0}{Nature {\bf 568}, 61 (2019).}
\bibitem{Patel2023} K. Patel, G. Cai, H. Ando, and C. Chin, \href{https://doi.org/10.1103/PhysRevLett.131.083003}{Phys. Rev. Lett. {\bf 131}, 083003 (2023).}
\bibitem{FerrierBarbut2014} I. Ferrier-Barbut, M. Delehaye, S. Laurent, A. T. Grier, M. Pierce, B. S. Rem, F. Chevy, and C. Salomon, \href{https://doi.org/10.1126/science.1255380}{Science {\bf 345}, 1035 (2014).}
\bibitem{Roy2017} R. Roy, A. Green, R. Bowler, and S. Gupta, \href{https://doi.org/10.1103/PhysRevLett.118.055301}{Phys. Rev. Lett. {\bf 118}, 055301 (2017).}
\bibitem{Fritsche2021} I. Fritsche, C. Baroni, E. Dobler, E. Kirilov, Bo Huang, R. Grimm, G. M. Bruun, and P. Massignan, \href{https://doi.org/10.1103/PhysRevA.103.053314}{Phys. Rev. A {\bf 103}, 053314 (2021).}
\bibitem{Duda2023} M. Duda, X.-Y. Chen, A. Schindewolf, R. Bause, J. von Milczewski, R. Schmidt, I. Bloch, X.-Y. Luo, \href{https://doi.org/10.1038/s41567-023-01948-1}{Nature Physics {\bf 19}, 720 (2023).}


\bibitem{Saam1969} W.F. Saam, \href{https://doi.org/10.1016/0003-4916(69)90250-4}{Ann. Phys. {\bf 53}, 239 (1969).}
\bibitem{Molmer1998} K. M{\o}lmer, \href{https://doi.org/10.1103/PhysRevLett.80.1804}{Phys. Rev. Lett. {\bf 80}, 1804 (1998).}
\bibitem{Viverit2000} L. Viverit, C. J. Pethick, and H. Smith, \href{https://doi.org/10.1103/PhysRevA.61.053605}{Phys. Rev. A {\bf 61}, 053605 (2000).}
\bibitem{Albus2002} A. P. Albus, S. A. Gardiner, F. Illuminati, and M. Wilkens, \href{https://doi.org/10.1103/PhysRevA.65.053607}{Phys. Rev. A {\bf 65}, 053607 (2002).}
\bibitem{Sogo2002} T. Sogo, T. Miyakawa, T. Suzuki, and H. Yabu, \href{https://doi.org/10.1103/PhysRevA.66.013618}{Phys. Rev. A {\bf 66}, 013618 (2002).}
\bibitem{Viverit2002} L. Viverit and S. Giorgini, \href{https://doi.org/10.1103/PhysRevA.66.063604}{Phys. Rev. A {\bf 66}, 063604 (2002).}
\bibitem{Capuzzi2003} P. Capuzzi, A. Minguzzi, and M. P. Tosi, \href{https://doi.org/10.1103/PhysRevA.68.033605}{Phys. Rev. A {\bf 68}, 033605 (2003).}

\bibitem{Zheng2021} D.-C. Zheng, C.-R. Ye, L. Wen, and R. Liao, \href{https://doi.org/10.1103/PhysRevA.103.L021301}{Phys. Rev. A {\bf 103}, L021301 (2021).}
\bibitem{Manabe2021} K. Manabe and Y. Ohashi, \href{https://doi.org/10.1103/PhysRevA.103.063317}{Phys. Rev. A {\bf 103}, 063317 (2021).}

\bibitem{Yu2011}  Z.-Q. Yu, S. Zhang, and H. Zhai, \href{https://doi.org/10.1103/PhysRevA.83.041603}{Phys. Rev. A {\bf 83}, 041603(R) (2011).}

\bibitem{Avdeenkov2006} A. V. Avdeenkov, D. C. E. Bortolotti, and J. L. Bohn, \href{https://doi.org/10.1103/PhysRevA.74.012709}{Phys. Rev. A {\bf 74}, 012709 (2006).}
\bibitem{Watanabe2008} T. Watanabe, T. Suzuki, and P. Schuck, \href{https://doi.org/10.1103/PhysRevA.78.033601}{Phys. Rev. A {\bf 78}, 033601 (2008).}
\bibitem{Song2011} J.-L. Song and F. Zhou, \href{https://doi.org/10.1103/PhysRevA.84.013601}{Phys. Rev. A {\bf 84}, 013601 (2011).}
\bibitem{Kharga2017} D. Kharga, H. Tajima, P. van Wyk, D. Inotani, and Y. Ohashi, \href{https://doi.org/10.7566/JPSJ.86.074302}{J. Phys. Soc. Jpn. {\bf 86}, 074302 (2017).}

\bibitem{Marchetti2008} F. M. Marchetti, C. J. M. Mathy, David A. Huse, and M. M. Parish, \href{https://doi.org/10.1103/PhysRevB.78.134517}{Phys. Rev. B {\bf 78}, 134517 (2008).}
\bibitem{Powell2005} S. Powell, S. Sachdev, and H. P. B\"uchler,
\href{https://doi.org/10.1103/PhysRevB.72.024534}{Phys. Rev. B {\bf 72}, 024534 (2005).}
\bibitem{Ludwig2011} D. Ludwig, S. Floerchinger, S. Moroz, and C. Wetterich, \href{https://doi.org/10.1103/PhysRevA.84.033629}{Phys. Rev. A {\bf 84}, 033629 (2011).}
\bibitem{Massignan2014} P. Massignan, M. Zaccanti, G.M. Bruun, \href{https://doi.org/10.1088/0034-4885/77/3/034401}{Rep. Prog. Phys. {\bf 77}, 034401 (2014).}
\bibitem{Guidini2015} A. Guidini, G. Bertaina, D. E. Galli, and P. Pieri, \href{https://doi.org/10.1103/PhysRevA.91.023603}{Phys. Rev. A {\bf 91}, 023603 (2015).}
\bibitem{Bertaina2013} G. Bertaina, E. Fratini, S. Giorgini, and P. Pieri, \href{https://doi.org/10.1103/PhysRevLett.110.115303}{Phys. Rev. Lett. {\bf 110}, 115303 (2013).}
\bibitem{Fratini2010} E. Fratini and P. Pieri, \href{https://doi.org/10.1103/PhysRevA.81.051605}{Phys. Rev. A {\bf 81}, 051605(R) (2010).}
\bibitem{Fratini2012} E. Fratini and P. Pieri, \href{https://doi.org/10.1103/PhysRevA.85.063618}{Phys. Rev. A {\bf 85}, 063618 (2012).}

\bibitem{Manabe2019} K. Manabe, D. Inotani, and Y. Ohashi, \href{https://doi.org/10.1103/PhysRevA.100.063609}{Phys. Rev. A {\bf 100}, 063609 (2019).}

\bibitem{Fratini2013} E. Fratini and P. Pieri, \href{https://doi.org/10.1103/PhysRevA.88.013627}{Phys. Rev. A {\bf 88}, 013627 (2013).}
\bibitem{Sogo2013} T. Sogo, P. Schuck, and M. Urban, \href{https://doi.org/10.1103/PhysRevA.88.023613}{Phys. Rev. A {\bf 88}, 023613 (2013).}


\bibitem{Guidini2014} A. Guidini, G. Bertaina, E. Fratini, and P. Pieri, \href{https://doi.org/10.1103/PhysRevA.89.023634}{Phys. Rev. A {\bf 89}, 023634 (2014).}
\bibitem{Hryhorchak2023} O. Hryhorchak, V. Pastukhov, \href{https://doi.org/10.1088/1751-8121/accda4}{J. Phys. A: Math. Theor. {\bf 56}, 205003 (2023).}
\bibitem{Pastukhov2024} V. Pastukhov, \href{https://doi.org/10.1016/j.aop.2024.169745}{Ann. Phys. {\bf 468}, 169745 (2024).}

\bibitem{Shen2024} X. Shen, N. Davidson, G. M. Bruun, M. Sun, and Z. Wu, \href{https://doi.org/10.1103/PhysRevLett.132.033401}{Phys. Rev. Lett. {\bf 132}, 033401 (2024).}
\bibitem{Gualerzi2025} C. Gualerzi, L. Pisani, and P. Pieri, \href{https://doi.org/10.21468/SciPostPhys.19.2.039}{SciPost Phys. {\bf 19}, 039 (2025).}

\bibitem{GuoTajima2024} Y. Guo and H. Tajima, \href{https://doi.org/10.1103/PhysRevA.109.013319}{Phys. Rev. A {\bf 109}, 013319 (2024).}

\bibitem{Milczewski2022} J. von Milczewski, F. Rose, R. Schmidt, \href{https://doi.org/10.1103/PhysRevA.105.013317}{Phys. Rev. A {\bf 105}, 013317 (2022).}	
\bibitem{Pisani2025} L. Pisani, P. Bovini, F. Pavan, and P. Pieri, \href{https://doi.org/10.21468/SciPostPhys.18.3.076}{SciPost Phys. {\bf 18}, 076 (2025).}

\bibitem{Foster2026} S. Foster, O. Bleu, J. Levinsen, and M. M. Parish, \href{https://doi.org/10.1103/5pr6-5fmd}{Phys. Rev. Lett. {\bf 137}, 073402 (2026).}

\bibitem{Efimov1970} V. Efimov, \href{https://doi.org/10.1016/0370-2693(70)90349-7}{Phys. Lett. B {\bf 33}, 563 (1970).}
\bibitem{Naidon2017} P. Naidon and S. Endo, \href{https://doi.org/10.1088/1361-6633/aa50e8}{Rep. Prog. Phys. {\bf 80}, 056001 (2017).}
\bibitem{Cui2014} X. Cui, \href{https://doi.org/10.1103/PhysRevA.90.041603}{Phys. Rev. A {\bf 90}, 041603(R) (2014).}

\bibitem{Cazalilla2003} M. A. Cazalilla and A. F. Ho, \href{https://doi.org/10.1103/PhysRevLett.91.150403}{Phys. Rev. Lett. {\bf 91}, 150403 (2003).}
\bibitem{Imambekov2006} A. Imambekov and E. Demler, \href{https://doi.org/10.1103/PhysRevA.73.021602}{Phys. Rev. A {\bf 73}, 021602(R) (2006).}
\bibitem{Mathey2004} L. Mathey, D.-W. Wang, W. Hofstetter, M. D. Lukin, and E. Demler, \href{https://doi.org/10.1103/PhysRevLett.93.120404}{Phys. Rev. Lett. {\bf 93}, 120404 (2004).}

\bibitem{Buchler2007} H. P. B\"uchler, A. Micheli, and P. Zoller, \href{https://doi.org/10.1038/nphys678}{Nat. Phys. {\bf 3}, 726 (2007).}
\bibitem{Daley2009} A. J. Daley, J. M. Taylor, S. Diehl, M. Baranov, and P. Zoller, \href{https://doi.org/10.1103/PhysRevLett.102.040402}{Phys. Rev. Lett. {\bf 102}, 040402 (2009).}
\bibitem{Mazets2008} I. E. Mazets, T. Schumm, and J. Schmiedmayer, \href{https://doi.org/10.1103/PhysRevLett.100.210403}{Phys. Rev. Lett. {\bf 100}, 210403 (2008).}
\bibitem{Hammond2022} A. Hammond, L. Lavoine, and T. Bourdel, \href{https://doi.org/10.1103/PhysRevLett.128.083401}{Phys. Rev. Lett. {\bf 128}, 083401 (2022).}
\bibitem{Tiengo2025} S. Tiengo, R. Eid, and T. Bourdel, \href{https://doi.org/10.1103/PhysRevA.111.053319}{Phys. Rev. A {\bf 111}, 053319 (2025).}
\bibitem{Petrov2014a} D. S. Petrov, \href{https://doi.org/10.1103/PhysRevLett.112.103201}{Phys. Rev. Lett. {\bf 112}, 103201 (2014).}
\bibitem{Petrov2014b} D. S. Petrov, \href{https://doi.org/10.1103/PhysRevA.90.021601}{Phys. Rev. A {\bf 90}, 021601(R) (2014).}
\bibitem{Hammer2013} H.-W. Hammer, A. Nogga, and A. Schwenk, \href{https://doi.org/10.1103/RevModPhys.85.197}{Rev. Mod. Phys. {\bf 85}, 197 (2013).}
\bibitem{Endo2025} S. Endo, E. Epelbaum, P. Naidon, Y. Nishida, K. Sekiguchi, and Y. Takahashi, \href{https://doi.org/10.1140/epja/s10050-024-01467-4}{Eur. Phys. J. A {\bf 61}, 9 (2025).}
\bibitem{Mistakidis2023} S. I. Mistakidis, A. G. Volosniev, R. E. Barfknecht, T. Fogarty, Th. Busch, A. Foerster, P. Schmelcher, and N. T. Zinner, \href{https://doi.org/10.1016/j.physrep.2023.10.004}{Phys. Rep. {\bf 1042}, 1 (2023).}
\bibitem{PricoupenkoPetrov2018} A. Pricoupenko and D. S. Petrov, \href{https://doi.org/10.1103/PhysRevA.97.063616}{Phys. Rev. A {\bf 97}, 063616 (2018).}

\bibitem{Valiente2019} M. Valiente, \href{https://doi.org/10.1103/PhysRevA.100.013614}{Phys. Rev. A {\bf 100}, 013614 (2019).}
\bibitem{Pricoupenko2019} A. Pricoupenko and D. S. Petrov, \href{https://doi.org/10.1103/PhysRevA.100.042707}{Phys. Rev. A {\bf 100}, 042707 (2019).}
\bibitem{Pricoupenko2021} A. Pricoupenko and D. S. Petrov, \href{https://doi.org/10.1103/PhysRevA.103.033326}{Phys. Rev. A {\bf 103}, 033326 (2021).}

\bibitem{Nishida2018} Y. Nishida, \href{https://doi.org/10.1103/PhysRevA.97.061603}{Phys. Rev. A {\bf 97}, 061603 (2018).}
\bibitem{Guijarro2018} G. Guijarro, A. Pricoupenko, G. E. Astrakharchik, J. Boronat, and D. S. Petrov, \href{https://doi.org/10.1103/PhysRevA.97.061605}{Phys. Rev. A {\bf 97}, 061605 (2018).}
\bibitem{Pricoupenko2018} L. Pricoupenko, \href{https://doi.org/10.1103/PhysRevA.97.061604}{Phys. Rev. A {\bf 97}, 061604 (2018).}

\bibitem{Pricoupenko_19} L. Pricoupenko, \href{https://doi.org/10.1103/PhysRevA.99.012711}{Phys. Rev. A {\bf 99}, 012711 (2019)}.
\bibitem{Morera2022} I. Morera, B. Julia-Diaz, M. Valiente, \href{https://doi.org/10.1103/PhysRevResearch.4.L042024}{Phys. Rev. Research {\bf 4}, L042024 (2022).}
\bibitem{Sekino2018} Y. Sekino and Y. Nishida, \href{https://doi.org/10.1103/PhysRevA.97.011602}{Phys. Rev. A {\bf 97}, 011602(R) (2018).}


\bibitem{Perez2025} D. P\'erez-Cruz and M. Valiente, \href{https://doi.org/10.1103/lvqx-g5l2}{Phys. Rev. Research {\bf 7}, 023310 (2025).}


\bibitem{Pastukhov2019} V. Pastukhov, \href{https://doi.org/10.1016/j.physleta.2018.12.006}{Phys.	Lett. A {\bf 383}, 894 (2019).}
\bibitem{Valiente_Pastukhov2019} M. Valiente and V. Pastukhov, \href{https://doi.org/10.1103/PhysRevA.99.053607}{Phys. Rev. A {\bf 99}, 053607 (2019).}

\bibitem{Sekino2021} Y. Sekino and Y. Nishida, \href{https://doi.org/10.1103/PhysRevA.103.043307}{Phys. Rev. A {\bf 103}, 043307 (2021).}
\bibitem{Valiente2020} M. Valiente, \href{https://doi.org/10.1103/PhysRevA.102.053304}{Phys. Rev. A {\bf 102}, 053304 (2020).}
\bibitem{Valiente2021} M. Valiente, \href{https://doi.org/10.1103/PhysRevA.103.L021302}{Phys. Rev. A {\bf 103}, L021302 (2021).}

\bibitem{Drut_18} J. E. Drut, J. R. McKenney, W. S. Daza, C. L. Lin, and C. R. Ord\'o\~nez, \href{https://doi.org/10.1103/PhysRevLett.120.243002}{Phys. Rev. Lett. {\bf 120}, 243002 (2018).}
\bibitem{Daza_19} W. S. Daza, J. E. Drut, C. L. Lin, and C. R. Ord\'o\~nez, \href{https://doi.org/10.1142/S0217732319502912}{Mod. Phys. Lett. A {\bf 34}, 1950291 (2019).}

\bibitem{McKenney2019} J. R. McKenney and J. E. Drut, \href{https://doi.org/10.1103/PhysRevA.99.013615}{Phys. Rev. A {\bf 99}, 013615 (2019).}
\bibitem{McKenney2020} J. R. McKenney, A. Jose, and J. E. Drut, \href{https://doi.org/10.1103/PhysRevA.102.023313}{Phys. Rev. A {\bf 102}, 023313 (2020).}
\bibitem{Akagami2021} S. Akagami, H. Tajima, and K. Iida, \href{https://doi.org/10.1103/PhysRevA.104.L041302}{Phys. Rev. A {\bf 104}, L041302 (2021).}
\bibitem{Tajima2022} H. Tajima, S. Tsutsui, T. M. Doi, and K. Iida, \href{https://doi.org/10.1103/PhysRevResearch.4.L012021}{Phys. Rev. Research {\bf 4}, L012021 (2022).}
\bibitem{Tajima2024} H. Tajima, K. Iida, and H. Liang, \href{https://doi.org/10.1103/PhysRevC.109.055203}{Phys. Rev. C {\bf 109}, 055203 (2024).}
\bibitem{Tajima2025} H. Tajima, K. Iida, T. Kojo, and H. Liang, \href{https://doi.org/10.1103/4ywp-752m}{Phys. Rev. Lett. {\bf 135}, 042701 (2025).}
\bibitem{Guo2023} Y. Guo and H. Tajima, \href{https://doi.org/10.1103/PhysRevA.108.043303}{Phys. Rev. A {\bf 108}, 043303 (2023).}


\bibitem{Hryhorchak_22} O. Hryhorchak, V. Pastukhov, \href{https://doi.org/10.1140/epja/s10050-022-00874-9}{Eur. Phys. J. A {\bf 58}, 215 (2022).}
\bibitem{Polkanov2024} V. Polkanov and V. Pastukhov, \href{https://doi.org/10.1103/PhysRevA.109.043322}{Phys. Rev. A {\bf 109}, 043322 (2024).}
\bibitem{Polkanov2026a} V. Polkanov, O. Hryhorchak, and V. Pastukhov, \href{https://doi.org/10.1016/j.aop.2026.170536}{Ann. Phys. {\bf 491} 170536 (2026).}
\bibitem{Polkanov2026b} {V. Polkanov and V. Pastukhov, \href{https://arxiv.org/abs/2604.04114}{arXiv:2604.04114.}}
\bibitem{Nishida2017} Y. Nishida, \href{https://doi.org/10.1103/PhysRevLett.118.230601}{Phys. Rev. Lett. {\bf 118}, 230601 (2017).}




\bibitem{Hugenholtz1959} N. M. Hugenholtz and D. Pines, \href{https://doi.org/10.1103/PhysRev.116.489}{Phys. Rev. {\bf 116}, 489 (1959).}




\bibitem{Bogoliubov1947} N. N. Bogoliubov, J. Phys. USSR {\bf 11}, 23 (1947).

\bibitem{Lieb1963} E. H. Lieb and W. Liniger, \href{https://doi.org/10.1103/PhysRev.130.1605}{Phys. Rev. {\bf 130}, 1605 (1963).}





\bibitem{Jager2020} J. Jager, R. Barnett, M. Will, M. Fleischhauer, \href{https://doi.org/10.1103/PhysRevResearch.2.033142}{Phys.
Rev. Research {\bf 2}, 033142 (2020).}

\bibitem{Volosniev2017} A. G. Volosniev, H.-W. Hammer, \href{https://doi.org/10.1103/PhysRevA.96.031601}{Phys. Rev. A {\bf 96},
031601(R) (2017).}
\bibitem{Pastukhov2019_imp} V. Pastukhov, \href{https://doi.org/10.1016/j.physleta.2019.05.018}{Phys. Lett. A {\bf 383}, 2610 (2019).}
\bibitem{Panochko2019} G. Panochko, V. Pastukhov, \href{https://doi.org/10.1016/j.aop.2019.167933}{Ann. Phys. {\bf 409}, 167933 (2019).} 


\bibitem{Hryhorchak_24} O. Hryhorchak, G. Panochko, and V. Pastukhov, 	\href{https://doi.org/10.1016/j.aop.2025.170296}{Ann. Phys. {\bf 484}, 170296 (2026).}







\bibitem{Pricoupenko2025} L. Pricoupenko, \href{https://doi.org/10.1103/dg1j-txk4}{Phys. Rev. A {\bf 112}, 053324 (2025).}


\end{thebibliography}
\end{document}